\documentclass[a4paper,fleqn]{cas-sc}

\usepackage[authoryear,longnamesfirst]{natbib}

\def\tsc#1{\csdef{#1}{\textsc{\lowercase{#1}}\xspace}}
\tsc{WGM}
\tsc{QE}
\tsc{EP}
\tsc{PMS}
\tsc{BEC}
\tsc{DE}

\begin{document}
\let\WriteBookmarks\relax
\def\floatpagepagefraction{1}
\def\textpagefraction{.001}

\shorttitle{Dynamic MMG for Closed-Loop FES}

\shortauthors{Xiao Jin et~al.}

\title [mode = title]{Dynamic Mechanomyography Analysis for Muscle-State-Aware Closed-Loop Functional Electrical Stimulation}

\tnotetext[1]{This work was partly supported by the Royal Society of Edinburgh RG18325-10.}

%
\author[1,2]{Xiao Jin}
\fnmark[1]

\author[2]{Cong Liu}
\fnmark[1]

\author[3]{Bo Xiao}
\fnmark[1]

\author[2,4]{Zhenhua Yu}
\cormark[1]
\ead{zhenhua.yu@abdn.ac.uk}

\affiliation[1]{
    organization={Dyson School of Design Engineering, Imperial College London},
    city={London},
    postcode={SW7 2DB},
    country={UK}
}

\affiliation[2]{
    organization={Department of Computer Science, University of Aberdeen},
    city={Aberdeen},
    postcode={AB24 3UE},
    country={UK}
}

\affiliation[3]{
    organization={School of Robotics, Xi'an Jiaotong-Liverpool University (XJTLU)},
    city={ Suzhou, },
    postcode={215000},
    country={China}
}

\affiliation[4]{
    organization={Department of Mechanical Engineering, Imperial College London},
    city={London},
    postcode={SW7 2DB},
    country={UK}
}

\cortext[cor1]{Corresponding author}

\fntext[fn1]{Xiao Jin and Cong Liu contributed equally to this work.}

\begin{abstract}
Continuous monitoring of muscle responses during functional electrical stimulation (FES) is challenging because stimulation artifacts can obscure surface electromyography. This study presents an integrated mechanomyography--FES (MMG--FES) framework that uses stimulation-evoked mechanical responses to inform stimulation adjustment. A capacitive MEMS microphone-based module acquired MMG during active FES across nine representative muscle groups. Root mean square (RMS), mean power frequency, and spectral entropy characterized response amplitude and spectral organization, while dynamic indices described directional evolution, local instability, and deviation from an initial reference state. An exploratory retrospective long short-term memory classifier evaluated three index-derived operational categories, termed Maintain, Escalate, and Stop, using a random 70:30 sequence-level training--testing split. Classification performance represented agreement with the index-derived labels and did not establish subject-independent fatigue recognition. System-level feasibility was examined in a five-round study involving five male participants, with three receiving MMG-guided stimulation and two receiving fixed-duration stimulation. Mean cumulative stimulation time was 129.8~min in the feedback group and 181.6~min in the fixed-duration group, corresponding to 28.5\% less stimulation time. In post-recovery elbow-flexion assessments using a 2~kg dumbbell, all three feedback participants showed higher task MMG RMS and lower within-task RMS variability in the final round than in the first. Additional tests during active FES showed comparable RMS values during 1.5~h of wear, simulated perspiration, and ambient noise, whereas loose attachment substantially attenuated the response. These findings support stimulation-compatible MMG sensing and preliminary feasibility of feedback-guided stimulation with repeated task assessment. Direct strength gains and comparative training efficacy remain to be established.
\end{abstract}



\maketitle

\section{Introduction}

The regulation of skeletal muscle activity is fundamental to human movement, physical performance, and long-term musculoskeletal health \cite{Tieland2017Skeletal,McLeod2016Live}. Maintaining adequate muscle strength and neuromuscular coordination is essential for mobility, injury prevention, rehabilitation, and healthy aging \cite{Zhong2023Post‐translational,Crescioli2020Targeting}. Beyond voluntary exercise, neuromuscular electrical stimulation (NMES) has become an established approach for externally activating skeletal muscle through transcutaneous electrical pulses \cite{Sheffler2007Neuromuscular}. Its portability and programmability have expanded its use from neurological rehabilitation to home-based muscle conditioning, physical training, and wearable assistive systems \cite{Shaikh2025Skeletal,Ackermann2024Unlocking,Sharma2025Development}.

\begin{figure}
\centering
\includegraphics[width=0.6\linewidth]{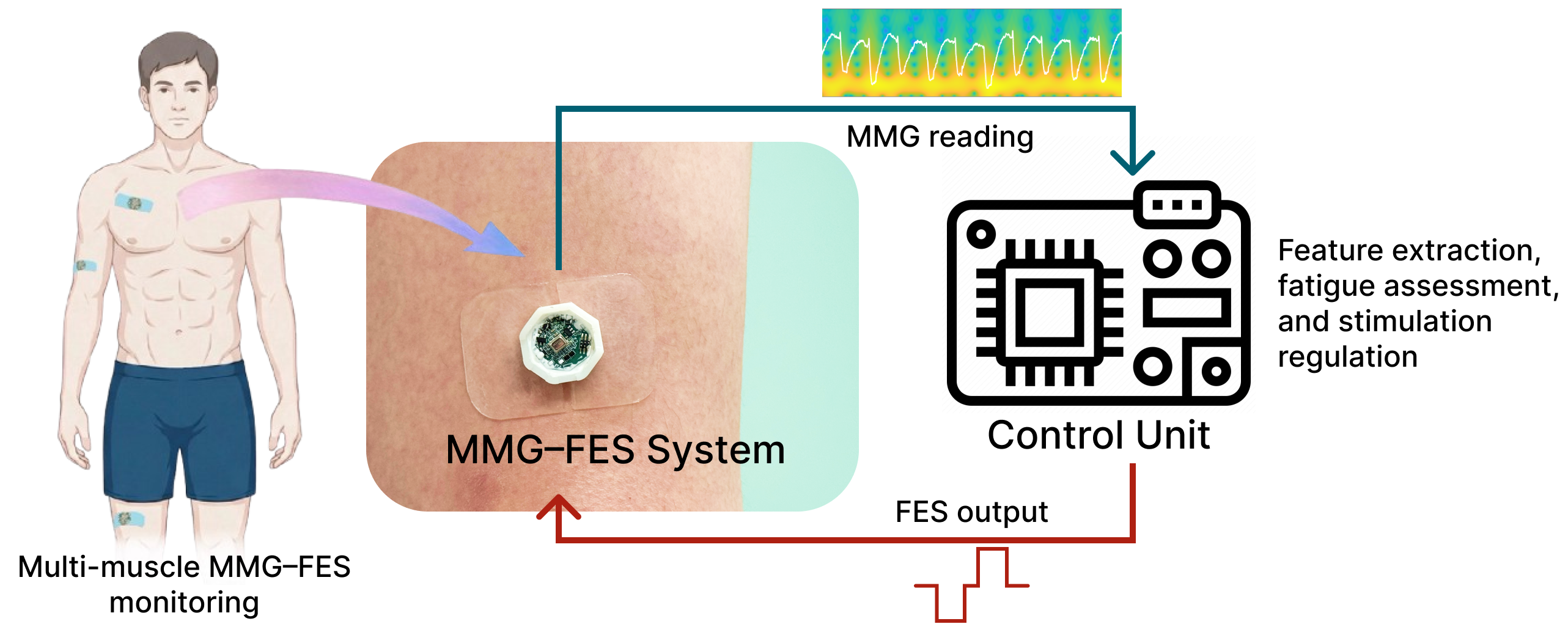}
\caption{Overview of the proposed muscle-state--aware MMG--FES framework. 
The wearable MMG--FES module enables multi-muscle mechanical monitoring during electrical stimulation. Acquired MMG signals are processed by the control unit for feature extraction and fatigue-state assessment, which subsequently guides regulation of the FES output, establishing an integrated sensing--decision--stimulation workflow.}
\label{fig:modal_spring}
\end{figure}

Within the broader NMES framework, functional electrical stimulation (FES) is commonly used to generate controlled muscle contractions for task-oriented functions such as grasping, standing, and gait restoration \cite{Marquez-Chin2020Functional,Milosevic2020Why}. Surface FES (sFES), delivered through non-invasive electrodes, further improves accessibility and supports repeated or home-based use \cite{Khan2023A,Sousa2022Usability}. Previous studies have demonstrated that electrical stimulation can improve muscle strength, mobility, and functional performance across both clinical and non-clinical populations \cite{Jones2016Neuromuscular,Rahmati2021Effects,Happ2021Neuromuscular}. Advances in portable stimulators, flexible electrodes, and programmable stimulation protocols have therefore enabled FES to evolve from a primarily rehabilitation-oriented technology toward broader wearable neuromuscular modulation \cite{Male,Gon}.

Despite these advances, most FES systems remain predominantly input-driven. Stimulation frequency, pulse width, duty cycle, and intensity are generally predefined or manually adjusted, while the actual mechanical response produced by the stimulated muscle is not continuously incorporated into the control process. This distinction is important because the same electrical stimulation parameters do not necessarily generate the same contraction across individuals, muscles, electrode placements, or physiological states. Stimulation effectiveness can also change progressively during prolonged activation because of altered muscle recruitment, mechanical adaptation, and fatigue \cite{Gravholt2025Feasibility,Yoo2023Effects,Mukherjee2022Electrical}. Consequently, controlling the electrical input alone does not guarantee that the desired muscle response is maintained. A muscle-state-aware FES system therefore requires a continuous feedback signal capable of verifying stimulation-evoked contraction, quantifying changes in mechanical response, and providing information for subsequent adjustment of the stimulation level.

Reliable muscle-state monitoring during active stimulation remains technically challenging. Multiple sensing modalities have been investigated for neuromuscular monitoring, including electromyography (EMG), force myography (FMG), and sonomyography (SMG) \cite{phinyomark2018feature,xia2020review,yang2021wearable}. Surface EMG is particularly well established for measuring muscle electrical activation \cite{de2009surface}; however, its use during FES is complicated by stimulation-induced electrical artifacts. High-amplitude stimulation pulses can saturate acquisition circuits, introduce stimulation-synchronized transients, and obscure the underlying voluntary or evoked muscle activity \cite{mandrile2003stimulation}. Artifact-reduction methods including blanking, adaptive filtering, and template subtraction can partially recover the signal, but often require additional processing and may reduce usable signal duration or introduce latency \cite{Xu2024An}. These limitations complicate the use of EMG as a continuous feedback source when sensing and stimulation must operate simultaneously.

Mechanomyography (MMG) provides an alternative representation of muscle activity by measuring the low-frequency mechanical oscillations generated during muscle contraction, typically within approximately 5--100~Hz \cite{orizio1993muscle,11399890}. These oscillations reflect the mechanical consequences of motor-unit recruitment and musculotendon dynamics and have been associated with muscle force output, contraction characteristics, and fatigue-related changes \cite{Rohln2020A,11276866,liu2025continuous,uwamahoro2021assessment}. Because MMG measures mechanical rather than electrical activity, it is inherently less susceptible to stimulation-induced electrical artifacts. This characteristic enables MMG to remain active while FES is being delivered, making it suitable not only for detecting fatigue-related changes but, more fundamentally, for continuously observing whether electrical stimulation produces an effective mechanical muscle response. Recent studies have demonstrated the feasibility of using MMG to monitor electrically evoked contraction and neuromuscular changes under stimulation conditions \cite{Ha}, supporting its potential as a feedback modality for closed-loop FES.

However, existing MMG and FES systems are still commonly implemented as separate sensing and stimulation components, or rely on acquisition strategies in which sensing and stimulation are temporally or functionally separated \cite{Gons}. More importantly, a continuous feedback pathway in which stimulation-evoked MMG is acquired during active FES, interpreted as the resulting mechanical muscle state, and subsequently used to regulate stimulation remains insufficiently investigated. For closed-loop operation, the sensing layer must provide more than the presence of a muscle vibration signal: it must capture the magnitude, temporal evolution, spectral organization, and stability of the evoked mechanical response so that changes in muscle state can be distinguished from transient signal fluctuations.

To address this problem, this study presents an integrated MMG--FES framework that uses continuously acquired muscle mechanical responses to inform stimulation control. A capacitive MEMS microphone-based sensing module records stimulation-evoked vibrations during active FES. RMS, mean power frequency, and spectral entropy characterize the amplitude and spectral organization of the response, while complementary dynamic indices quantify its directional evolution, local instability, and deviation from an initial reference state. Temporal feature sequences are then used to identify protocol-defined muscle--state classes and map them to stimulation-maintenance, progression, or termination actions. The framework is evaluated from stimulation-compatible sensing and subject-independent state classification to a five-round comparison of MMG-guided and fixed-duration stimulation, with repeated post-recovery loaded elbow-flexion assessments.

The main contributions of this work are threefold. First, an integrated MMG--FES module enables concurrent mechanical sensing and electrical stimulation, with sensing compatibility examined against surface EMG and across nine representative muscle groups. Second, a dynamic signal-processing framework combines interpretable trend, instability, and baseline-referenced state-deviation measures, alongside an exploratory temporal classifier evaluated against MMG-derived operational labels. Third, the sensing and decision components are implemented within a muscle-state-aware stimulation workflow and evaluated through repeated stimulation, recovery, and functional assessment. The five-round study quantifies cumulative stimulation time and subsequent MMG and movement characteristics, providing preliminary experimental evidence for feedback-guided operation. Together, these contributions establish a practical connection between continuous mechanical-response monitoring, temporal state interpretation, and adaptive stimulation delivery.

\section{Integrated MMG--FES System and Stimulation-Compatible Sensing}
\label{Hard}
All experimental procedures were approved by the University of Aberdeen Ethics Committee (ID: 8891100) and were conducted in a controlled laboratory environment. The integrated MMG--FES system was evaluated under both voluntary contraction and active electrical stimulation conditions to verify its ability to continuously capture stimulation-evoked mechanical muscle responses. All MMG channels were sampled at 2150~Hz. Experimental sessions were distributed over two weeks to reduce carry-over fatigue and improve repeatability across repeated measurements.

\subsection{Integrated MMG--FES Sensing and Stimulation Module}
The proposed MMG--FES module was designed to provide continuous mechanical feedback during active electrical stimulation. Unlike conventional architectures in which sensing and stimulation are implemented as separate functional units, the present design co-locates MMG acquisition and FES delivery within a single wearable module. This configuration allows stimulation-evoked muscle vibrations to be continuously recorded while stimulation remains active, thereby providing a direct measurement of the mechanical response generated by the applied electrical input.

\begin{figure}
    \centering
    \includegraphics[width=0.6\linewidth]{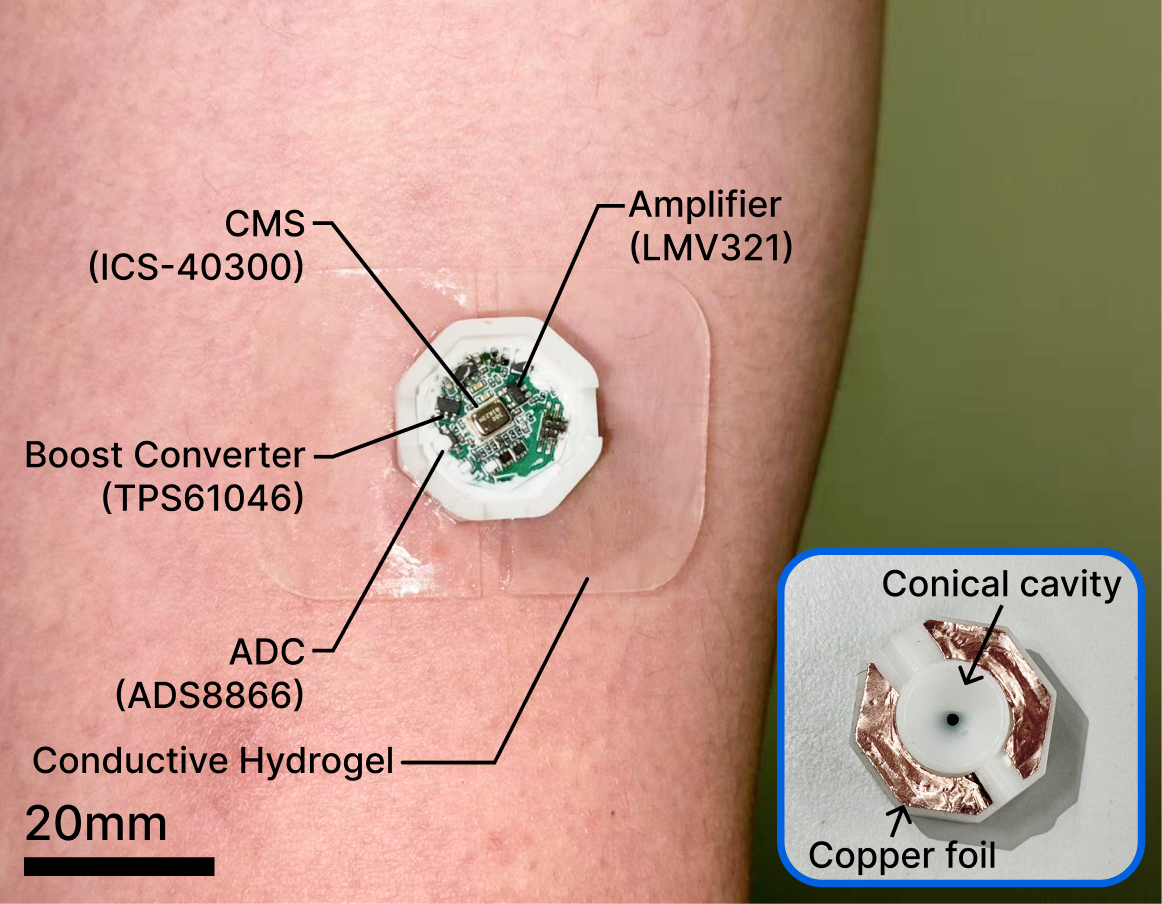}
    \caption{(a) Top view of the MMG-FES PCB showing the CMS microphone (ICS-40300), analog front-end amplifier (LMV321), ADC (ADS8866), boost converter (TPS61046), and H-bridge circuit. (b) Bottom view of the module showing the conical acoustic cavity and copper foil layer. Scale bar: 20mm.}
    \label{ss}
\end{figure}

As shown in Fig.~\ref{ss}, the system adopts a single-layer PCB architecture that co-locates MMG acquisition and FES circuitry, while high-level processing is performed by an external unit through a wired interface. A capacitive MEMS microphone captures sub-100~Hz muscle vibrations, which are amplified and digitized for real-time feature extraction. In parallel, a programmable current-controlled stimulation stage generates symmetric biphasic square-wave pulses for transcutaneous muscle stimulation. This consolidated architecture was designed to reduce interference between the sensing and stimulation pathways while maintaining continuous MMG acquisition during active stimulation.

The integrated MMG--FES module is housed in a compact hexagonal enclosure measuring 23~mm in width and 12~mm in height, with a mass of approximately 4~g. A conical acoustic cavity aligns the microphone inlet with the skin-contact interface to facilitate vibration coupling. The PCB is encapsulated in silicone to improve moisture resistance and mechanical stability while preserving low-frequency sensing performance. Electrical stimulation is delivered through a conductive hydrogel electrode positioned beneath the sensing module, which also supports skin adhesion during movement. The slightly protruding sensing interface maintains mechanical contact with the skin, supporting consistent MMG acquisition during stimulation.

The electrical stimulation module delivers symmetric biphasic square-wave pulses at three preset frequencies of 5, 15, and 25~Hz, with a duty cycle of 50\%. These frequencies represent the low-, intermediate-, and higher-frequency conditions within the tested protocol and were selected to examine stimulation-evoked mechanical responses under different stimulation settings.

The stimulation output was constrained to a charge per pulse below 7~$\mu$C and a compliance voltage not exceeding 10~V. The estimated energy delivered through the skin electrodes per complete stimulation pulse remained below 300~mJ. These values describe the electrical output limits used in the experiments.

\subsection{Validation of Stimulation-Compatible MMG Acquisition}

\begin{figure}
\centering
\includegraphics[width=0.6\linewidth]{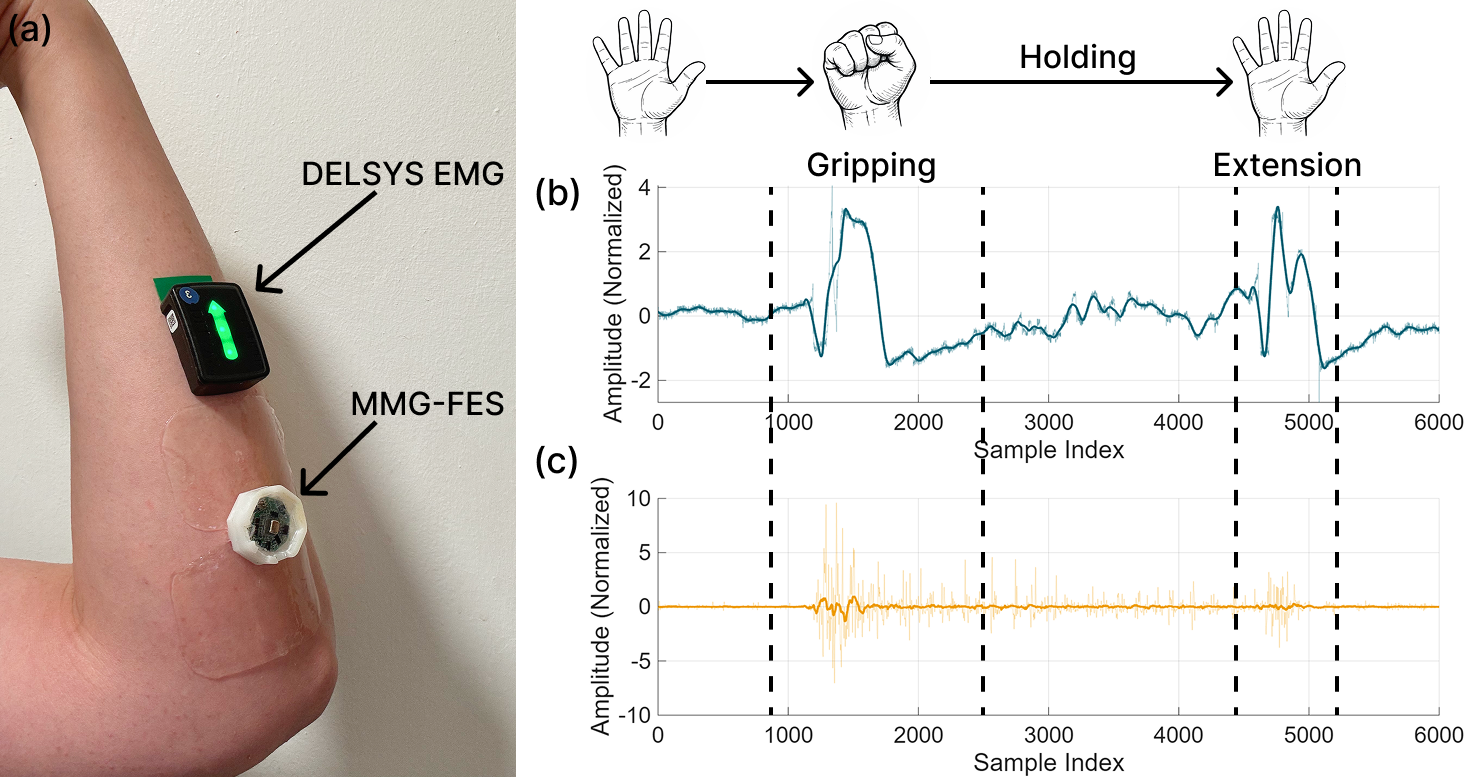}
\caption{
(a) Adjacent placement of the Delsys Trigno Avanti EMG and proposed MMG-FES sensor on the Flexor Carpi Ulnaris, FCU. (b) MMG-FES time-domain signal during gripping. (c) Corresponding EMG time-domain signal under the same condition.
}
\label{normal}
\end{figure}

Before evaluating simultaneous sensing and stimulation, the proposed MMG--FES module was first compared with conventional surface electromyography (EMG) under voluntary contraction conditions. This baseline experiment was used to verify that the MMG sensing pathway captures mechanically meaningful muscle activity in the absence of stimulation artifacts before examining its behavior during active FES. EMG signals were acquired using a Delsys Trigno Avanti wireless surface EMG sensor, a high-fidelity system widely used in biomechanics and neuromuscular research that records muscle electrical activity through integrated electrodes and transmits digitized signals with high signal-to-noise ratio and temporal resolution. For all baseline experiments, both the EMG electrodes and the MMG-FES sensor were placed on the flexor carpi ulnaris (FCU) muscle on the forearm, with the sensing location centered on the muscle belly to ensure stable sensor–muscle coupling and consistent experimental conditions, as illustrated in Fig.~\ref{normal}(a).

During the experiment, the subject performed a controlled hand motion sequence consisting of four phases: initial relaxation, rapid gripping, holding the grip for approximately 3 seconds, and subsequent release back to the relaxed state. Both sensing systems were able to detect the muscle activation associated with this motion sequence under a sampling frequency of 2150 Hz. Clear signal variations corresponding to the gripping and release phases can be observed in both recordings, indicating that the performed motion was reliably captured by both sensing modalities.

The MMG--FES signal exhibited clear mechanical transients during gripping and release, followed by a relatively stable response during sustained contraction, as shown in Fig.~\ref{normal}(b). The corresponding EMG recording also showed a distinct increase in electrical activity during gripping (Fig.~\ref{normal}(c)). These baseline results confirm that both modalities capture muscle activation under non-stimulated conditions, while representing different aspects of neuromuscular activity.

Following baseline validation under non-stimulated conditions, we evaluated the sensing behavior of the MMG–FES module and a conventional EMG system during functional electrical stimulation (FES). Electrical stimulation was applied at 15 Hz while subjects performed a sit-to-stand movement. Both sensors were positioned over the quadriceps muscle belly (approximately 15cm above the superior border of the patella) to ensure consistent muscle coverage and comparable sensor–muscle coupling conditions.

\begin{figure}
\centering
\includegraphics[width=0.6\linewidth]{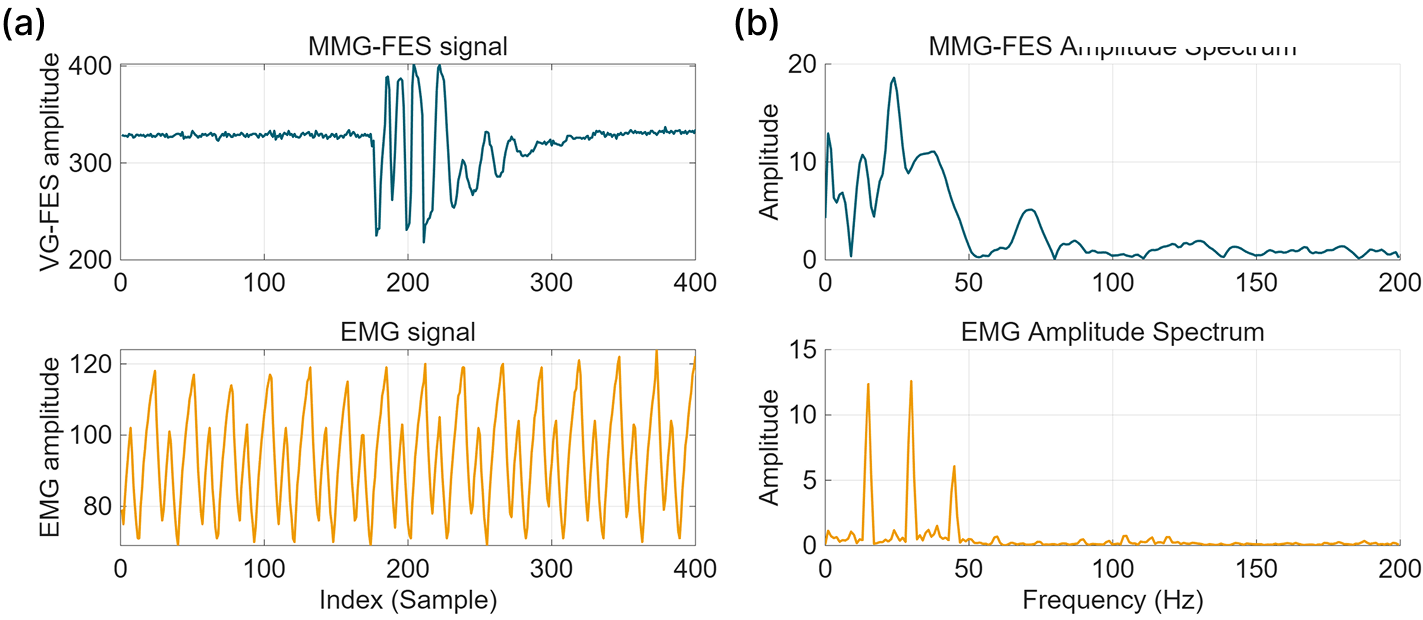}
\caption{Comparison of MMG and EMG during active 15-Hz functional electrical stimulation in a sit-to-stand task. (a) Time-domain recordings showing stimulation-synchronized artifacts in EMG and preserved muscle-related mechanical responses in MMG. (b) Corresponding amplitude spectra, where EMG exhibits strong stimulation-locked components and harmonics, whereas MMG retains distributed low-frequency mechanical information suitable for continuous muscle-state monitoring.}
\label{FES}
\end{figure}

As shown in the time-domain traces in Fig.~\ref{FES}(a), the EMG signal under active stimulation is dominated by stimulation-synchronized oscillations characterized by sharp periodic spikes. In contrast, the MMG–FES signal preserves movement-associated mechanical fluctuations. The corresponding amplitude spectra in Fig.~\ref{FES}(b) further show that EMG contains strong stimulation-locked peaks at the stimulation frequency and its harmonics, whereas MMG energy remains primarily distributed within the low-frequency band (\textless50 Hz) without dominant narrow-band stimulation artifacts.

These results demonstrate that MMG preserves interpretable mechanical information while electrical stimulation remains active. The proposed sensing pathway therefore provides continuous feedback on the actual muscle response generated by FES, establishing the signal-level foundation required for subsequent muscle-state estimation and closed-loop stimulation regulation.

\section{MMG-Based Characterization of Dynamic Muscle Responses under Electrical Stimulation}

\subsection{Cross-Muscle Stimulation-Evoked MMG Responses}

A total of five able-bodied participants (three males and two females) were recruited for the stimulation experiments. Participants were 21--25 years of age, with body mass ranging from 66 to 85~kg and height ranging from 157 to 176~cm, as summarized in Table~\ref{tab:participants}. All participants reported no history of neuromuscular or musculoskeletal disorders, mobility impairments, or skin conditions that could interfere with surface electrical stimulation or MMG sensing. Prior to participation, all individuals were informed of the experimental procedures and provided written informed consent.

\begin{table}[h!]
\centering
\caption{Physical characteristics of participants in the stimulation experiments.}
\label{tab:participants}
\begin{tabular}{lcccc}
\hline
\textbf{Participant} & \textbf{Sex} & \textbf{Weight (kg)} & \textbf{Height (cm)} & \textbf{Body composition} \\
\hline
P1 & M & 76 & 175 & Average \\
P2 & M & 80 & 168 & Higher adiposity \\
P3 & M & 85 & 176 & Solid \\
P4 & F & 73 & 167 & Solid \\
P5 & F & 66 & 157 & Lean \\
\hline
\end{tabular}
\end{table}

All trials were performed with participants seated in an upright position to reduce postural and motion-related variability. Participants were instructed to avoid voluntary movement whenever possible so that the recorded MMG signals predominantly represented stimulation-evoked mechanical responses. FES was delivered sequentially at 5, 15, and 25~Hz. Each stimulation stage lasted 4~min and was followed by a 30-s rest period before transition to the next stimulation level.

Nine representative superficial muscles distributed across the upper limb, lower limb, and trunk were evaluated: quadriceps femoris (M1), hamstrings (M2), tibialis anterior (M3), gastrocnemius (M4), biceps brachii (M5), deltoid (M6), forearm flexor (M7), pectoralis major (M8), and upper trapezius (M9). These muscles were selected to examine whether stimulation-evoked MMG responses could be reliably acquired across anatomically and mechanically distinct muscle groups commonly involved in rehabilitation, functional movement, and muscle conditioning~\cite{Flodin2022Effects,Li2025Effects}.

\begin{figure}
\centering
\includegraphics[width=1.0\linewidth]{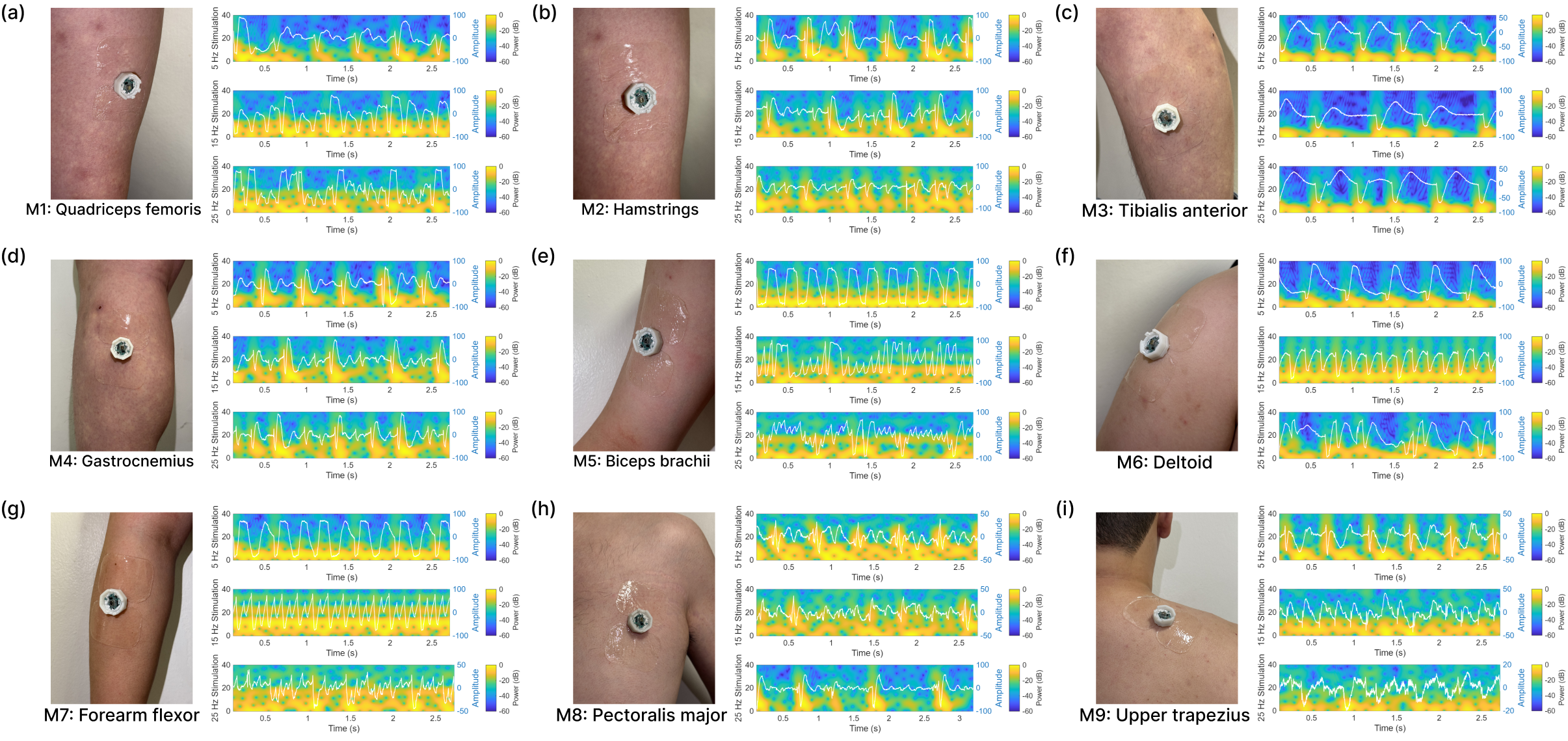}
\caption{
Stimulation-evoked MMG responses recorded from nine representative muscle groups under three FES conditions. 
(a) Quadriceps femoris (M1), 
(b) hamstrings (M2), 
(c) tibialis anterior (M3), 
(d) gastrocnemius (M4), 
(e) biceps brachii (M5), 
(f) deltoid (M6), 
(g) forearm flexor (M7), 
(h) pectoralis major (M8), and 
(i) upper trapezius (M9). 
For each muscle, the MMG response is shown during 5-, 15-, and 25-Hz stimulation, illustrating continuous acquisition of stimulation-evoked mechanical activity across anatomically distinct muscle groups.
}
\label{data}
\end{figure}

As shown in Fig.~\ref{data}, structured MMG responses were recorded from all nine muscle groups during active electrical stimulation at a sampling frequency of 2150~Hz. Despite differences in anatomical location, tissue thickness, muscle geometry, and sensor--skin coupling, stimulation-evoked mechanical activity remained clearly observable across the tested sites. Distinct response patterns were observed between muscle groups, reflecting differences in local mechanical properties and tissue coupling rather than a requirement for identical MMG waveforms across muscles.

The temporal organization of the MMG signals also changed with stimulation condition. At 5~Hz, individual stimulation-evoked contraction events were relatively well separated in time. At 15~Hz, the mechanical responses became denser, with increased temporal overlap between consecutive contractions. At 25~Hz, the signals exhibited more continuous vibration patterns and greater temporal variability. These observations indicate that the MMG signal contains information not only regarding the presence of stimulation-induced contraction but also regarding the mechanical response produced under different stimulation conditions.

Taken together, these results demonstrate that the integrated MMG--FES module can continuously capture stimulation-evoked muscle activity across multiple anatomical locations while electrical stimulation remains active. This cross-muscle sensing capability provides the signal-level basis for subsequent characterization of the dynamic mechanical state of the stimulated muscle.

\subsection{Temporal MMG Feature Representation}

Although the presence of stimulation-evoked MMG confirms that FES produces a measurable mechanical response, closed-loop regulation requires additional information regarding the magnitude, spectral organization, and temporal evolution of that response. Therefore, three complementary MMG descriptors were extracted from the recorded signals: root mean square (RMS), mean power frequency (MPF), and spectral entropy (SE).

These features characterize different aspects of the stimulation-evoked mechanical response. RMS represents vibration magnitude, MPF describes the spectral centroid of the mechanical response, and spectral entropy quantifies the dispersion and organization of vibration energy across the frequency spectrum. Their combined temporal evolution therefore provides a compact representation of changes in muscle mechanical state during sustained electrical stimulation.

\subsubsection*{1) Root Mean Square (RMS)}
Before RMS calculation, the mean value was subtracted from each analysis window to remove the DC offset. The RMS value within a sliding window of length $N$ was computed as

\begin{equation}
RMS(t) =
\sqrt{
\frac{1}{N}
\sum_{i=1}^{N} x_i^2
},
\end{equation}

where $x_i$ denotes the MMG samples within the analysis window. RMS provides an amplitude-domain representation of the stimulation-evoked mechanical vibration and therefore reflects changes in the magnitude of the measured muscle response.

\subsubsection*{2) Mean Power Frequency (MPF)}

The power spectral density $P(f_k)$ was estimated using Welch's method. The mean power frequency was calculated as

\begin{equation}
MPF(t) =
\frac{
\sum_{k} f_k P(f_k)
}{
\sum_{k} P(f_k)
},
\end{equation}

where $f_k$ represents the discrete frequency bins within the selected MMG frequency range. MPF represents the spectral centroid of the measured vibration and provides a measure of how the frequency distribution of the mechanical response changes over time.

\subsubsection*{3) Spectral Entropy (SE)}

The normalized power spectrum was first defined as

\begin{equation}
p_k =
\frac{
P(f_k)
}{
\sum_{k} P(f_k)
}.
\end{equation}

Spectral entropy was then calculated as

\begin{equation}
SE(t) =
-\sum_{k} p_k \log(p_k).
\end{equation}

To reduce dependence on spectral resolution, entropy was normalized by the maximum theoretical entropy:

\begin{equation}
SE_{\mathrm{norm}}(t) =
\frac{
SE(t)
}{
\log(K)
},
\end{equation}

where $K$ denotes the number of frequency bins. Higher normalized spectral entropy indicates that the vibration energy is distributed across a broader range of frequencies, whereas lower values indicate a more concentrated spectral organization.

All three features were computed using a sliding-window strategy with a window length of 5~s and a step size of 0.1~s to capture the temporal evolution of the muscle mechanical response during continuous stimulation. Together, RMS, MPF, and spectral entropy provide complementary descriptions of response magnitude, spectral redistribution, and spectral organization.

By tracking these descriptors over time, the MMG signal can therefore be represented not only as an instantaneous vibration measurement but as a continuously evolving mechanical state. This dynamic representation forms the basis for identifying transitions between stable stimulation responses and later mechanically altered or unstable states.

\subsection{Evolution of Mechanical Muscle State under Prolonged Stimulation}

\begin{figure}
\centering
\includegraphics[width=0.6\linewidth]{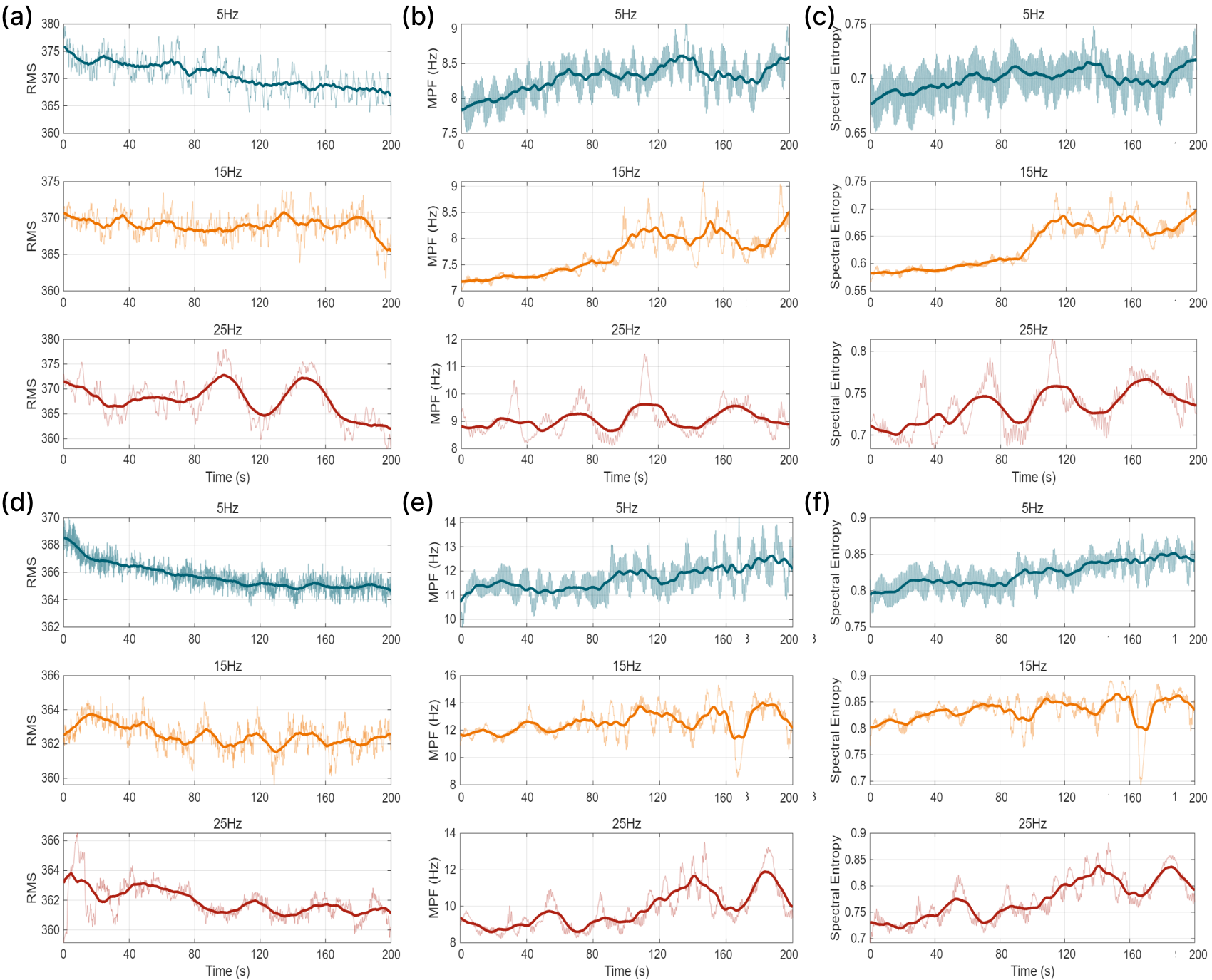}
\caption{
Temporal evolution of MMG-derived mechanical-state features during prolonged electrical stimulation at 5, 15, and 25~Hz. 
(a--c) Representative results from the quadriceps femoris (M1): 
(a) root mean square (RMS), 
(b) mean power frequency (MPF), and 
(c) normalized spectral entropy (SE). 
(d--f) Corresponding results from the forearm flexor (M7). 
The two anatomically distinct muscles exhibit comparable temporal changes in response magnitude, spectral distribution, and variability during sustained stimulation.
}
\label{mpf}
\end{figure}

During prolonged electrical stimulation, systematic changes were observed in RMS, MPF, and spectral entropy, as shown in Fig.~\ref{mpf}. Representative results from the quadriceps femoris (M1) and forearm flexor (M7) exhibited comparable temporal patterns despite their anatomical differences.

RMS generally decreased over time, indicating attenuation of the stimulation-evoked mechanical response, whereas MPF and spectral entropy showed overall upward trends, reflecting redistribution and increased dispersion of the MMG spectrum. These changes demonstrate that sustained stimulation alters both the amplitude and spectral organization of the muscle mechanical response.

At the later stimulation stages, particularly at 25~Hz, all three features exhibited stronger temporal fluctuations rather than smooth monotonic evolution. This suggests that changes in muscle state are characterized not only by directional feature shifts but also by increasing mechanical variability. Such behavior is important for closed-loop FES, because individual instantaneous feature values may not reliably distinguish transient fluctuations from sustained state transitions.

The observed trajectories are consistent with fatigue-related mechanical adaptation; however, stimulation frequency, elapsed stimulation time, and accumulated fatigue were not independently controlled because the stimulation sequence was fixed at 5, 15, and 25~Hz. Therefore, these features are interpreted primarily as descriptors of the evolving stimulation-evoked mechanical state. Their combined directional changes and temporal variability motivate the trend- and instability-based dynamic representation introduced in the following section.

\section{Dynamic Muscle-State Quantification and Control-State Mapping}

\subsection{Trend and Instability Representation}

The results in Section~3 showed that stimulation-evoked MMG responses evolve through both directional feature changes and increasing temporal variability. RMS generally decreased during prolonged stimulation, whereas MPF and spectral entropy exhibited overall upward trends. At later stimulation stages, all three descriptors also showed stronger local fluctuations. These observations indicate that the evolving mechanical state cannot be represented adequately by a single instantaneous feature value.

Accordingly, two complementary quantities were constructed: a trend index $T(t)$ describing the direction of coordinated feature evolution and an instability index $S(t)$ describing local mechanical variability. For this dynamic analysis, RMS, MPF, and SE were evaluated using 5-s windows with a 1-s step to reduce temporal redundancy while retaining sufficient resolution for state tracking.

Let $F_i(t)$ denote the window-wise value of feature $i$, where
$i\in\{\mathrm{RMS},\mathrm{MPF},\mathrm{SE}\}$. Within a local dynamics window containing 15 consecutive feature estimates, the relative temporal change rate was obtained by fitting a linear model to the logarithm of each feature:

\begin{equation}
\left(\hat{\alpha}_i(t),\hat{\beta}_i(t)\right)
=
\underset{\alpha,\beta}{\operatorname{arg\,min}}
\sum_{\tau\in\mathcal{W}_t}
\left[
\ln\!\left(\max(F_i(\tau),\epsilon_i)\right)
-\alpha-\beta\tau
\right]^2,
\label{eq:local_log_slope}
\end{equation}

where $\mathcal{W}_t$ denotes the local dynamics window and $\epsilon_i$ is a small positive constant used to prevent numerical instability. The estimated slope was converted to percentage change per minute as

\begin{equation}
r_i(t)=100\times60\times\hat{\beta}_i(t).
\label{eq:relative_rate}
\end{equation}

This logarithmic formulation expresses temporal change relative to the current feature magnitude, allowing RMS, MPF, and SE to be compared without directly combining quantities with different physical units.

Based on the dominant temporal directions observed experimentally during prolonged stimulation, the directed change vector was defined as

\begin{equation}
\mathbf{g}(t)=
\begin{bmatrix}
-r_{\mathrm{RMS}}(t) &
r_{\mathrm{MPF}}(t) &
r_{\mathrm{SE}}(t)
\end{bmatrix}^{\top}.
\label{eq:directed_rate}
\end{equation}

A positive component therefore represents evolution toward the dominant prolonged-stimulation pattern observed in Section~3, whereas a negative component represents an opposing or temporarily reversed change.

To determine the relative contribution of the three descriptors without manually assigning feature weights, principal component analysis (PCA) was applied to the directed change rates. For PCA estimation, each directed rate was winsorized at its 1st and 99th percentiles to reduce the influence of isolated transients and was subsequently standardized as

\begin{equation}
\tilde{g}_i(t)
=
\frac{g_i(t)-\mu_{g_i}}{\sigma_{g_i}},
\label{eq:rate_standardization}
\end{equation}

where $\mu_{g_i}$ and $\sigma_{g_i}$ denote the mean and standard deviation of the corresponding directed rate across the pooled valid analysis windows. The PCA input matrix was therefore

\begin{equation}
\mathbf{X}
=
\begin{bmatrix}
\tilde{g}_{\mathrm{RMS}}(1) &
\tilde{g}_{\mathrm{MPF}}(1) &
\tilde{g}_{\mathrm{SE}}(1) \\
\vdots & \vdots & \vdots \\
\tilde{g}_{\mathrm{RMS}}(N_w) &
\tilde{g}_{\mathrm{MPF}}(N_w) &
\tilde{g}_{\mathrm{SE}}(N_w)
\end{bmatrix},
\label{eq:pca_matrix}
\end{equation}

where $N_w$ denotes the total number of valid analysis windows.

Let $\mathbf{a}_1=[a_1,a_2,a_3]^{\top}$ denote the loading vector of the first principal component. The normalized absolute loadings were used as feature weights:

\begin{equation}
w_i
=
\frac{|a_i|}
{\sum_{j=1}^{3}|a_j|},
\qquad
w_i\geq0,
\qquad
\sum_{i=1}^{3}w_i=1.
\label{eq:pca_weights}
\end{equation}

\begin{figure}
\centering
\includegraphics[width=0.6\linewidth]{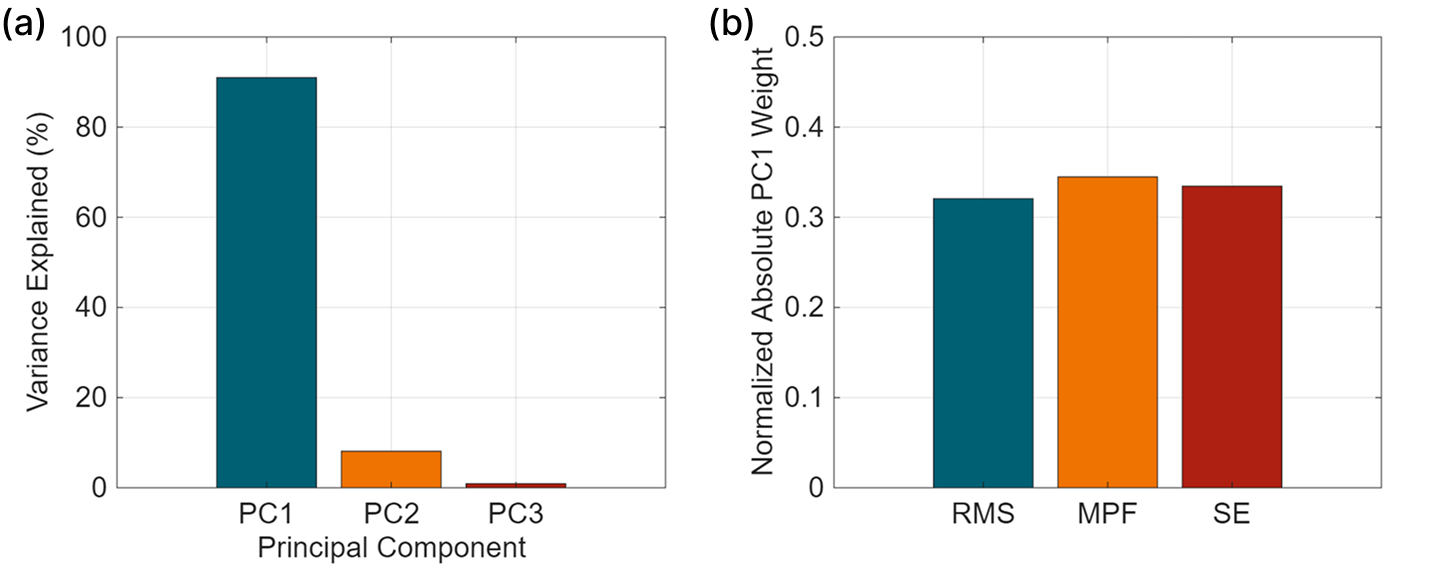}
\caption{
PCA analysis of MMG feature-change rates used for dynamic muscle-state representation.
(a) Variance explained by the first three principal components, with PC1 accounting for 90.98\% of the total standardized variance.
(b) Normalized absolute PC1 weights assigned to RMS, MPF, and spectral entropy (SE).
}
\label{fig:pca}
\end{figure}

As shown in Fig.~\ref{fig:pca}, PC1 explained 90.98\% of the total standardized change-rate variance. The resulting weights were $w_1=0.3207$ for RMS, $w_2=0.3448$ for MPF, and $w_3=0.3345$ for spectral entropy. The similar magnitudes indicate that the dominant temporal evolution was jointly represented by the three MMG descriptors rather than being dominated by a single feature.

The trend index was subsequently defined as

\begin{equation}
T(t)
=
w_1[-r_{\mathrm{RMS}}(t)]
+
w_2r_{\mathrm{MPF}}(t)
+
w_3r_{\mathrm{SE}}(t).
\label{eq:trend_index}
\end{equation}

The unit of $T(t)$ is \%\,min$^{-1}$. Positive values indicate that the coordinated feature trajectory follows the dominant prolonged-stimulation direction, whereas negative values indicate temporarily reversed evolution. Therefore, $T(t)$ is a signed directional descriptor and is not expected to increase monotonically.

To quantify local mechanical variability, the coefficient of variation of each feature was calculated within the same dynamics window:

\begin{equation}
C_i(t)
=
\frac{
\operatorname{SD}_{\tau\in\mathcal{W}_t}
\left[F_i(\tau)\right]
}{
\max\!\left(
\operatorname{mean}_{\tau\in\mathcal{W}_t}
|F_i(\tau)|,\epsilon_i
\right)
}.
\label{eq:local_cv}
\end{equation}

The instability index was then defined as

\begin{equation}
S(t)
=
100
\sqrt{
w_1C_{\mathrm{RMS}}^2(t)
+
w_2C_{\mathrm{MPF}}^2(t)
+
w_3C_{\mathrm{SE}}^2(t)
}.
\label{eq:instability_index}
\end{equation}

The factor of 100 expresses $S(t)$ as a percentage. A larger $S(t)$ indicates stronger relative fluctuation of the stimulation-evoked MMG response. Thus, $T(t)$ and $S(t)$ represent complementary aspects of dynamic muscle state: $T(t)$ describes the direction of coordinated feature evolution, whereas $S(t)$ describes the degree of local mechanical instability.

\subsection{Baseline-Referenced Composite State Index}

To summarize departures from the initial mechanical state, the first 30~s of valid dynamics during the 5-Hz stage was used as the baseline reference period, denoted by $\mathcal{B}$. For $x\in\{T,S\}$, the reference center was defined as

\begin{equation}
m_x
=
\operatorname{median}_{t\in\mathcal{B}}[x(t)],
\label{eq:reference_center}
\end{equation}

and the corresponding robust scale was calculated as

\begin{equation}
q_x
=
\max\left\{
1.4826\,\operatorname{MAD}_{t\in\mathcal{B}}[x(t)],
\frac{
\operatorname{IQR}_{t\in\mathcal{B}}[x(t)]
}{1.349},
\epsilon_x
\right\}.
\label{eq:reference_scale}
\end{equation}

The baseline-referenced scores were then defined as

\begin{equation}
Z_T(t)=\frac{T(t)-m_T}{q_T},
\qquad
Z_S(t)=\frac{S(t)-m_S}{q_S}.
\label{eq:reference_scores}
\end{equation}

For the present dataset, the reference parameters were
$m_T=14.0695$~\%\,min$^{-1}$,
$q_T=8.1375$~\%\,min$^{-1}$,
$m_S=2.8245$\%, and
$q_S=0.3861$\%.

A composite state-deviation index $FI(t)$ was subsequently defined as the Euclidean magnitude of positive departures from the baseline state:

\begin{equation}
FI(t)
=
\sqrt{
\left[\max(Z_T(t),0)\right]^2
+
\left[\max(Z_S(t),0)\right]^2
}.
\label{eq:composite_score}
\end{equation}

This formulation produces a non-negative and dimensionless index. An increase in $FI(t)$ indicates that directional evolution, mechanical instability, or both exceed their initial baseline levels. The index therefore summarizes the magnitude of deviation from the initial stimulation-evoked mechanical state. Although such deviations are consistent with fatigue-related changes during prolonged stimulation, $FI(t)$ should not be interpreted as a direct physiological fatigue percentage.

\begin{figure}
\centering
\includegraphics[width=0.6\linewidth]{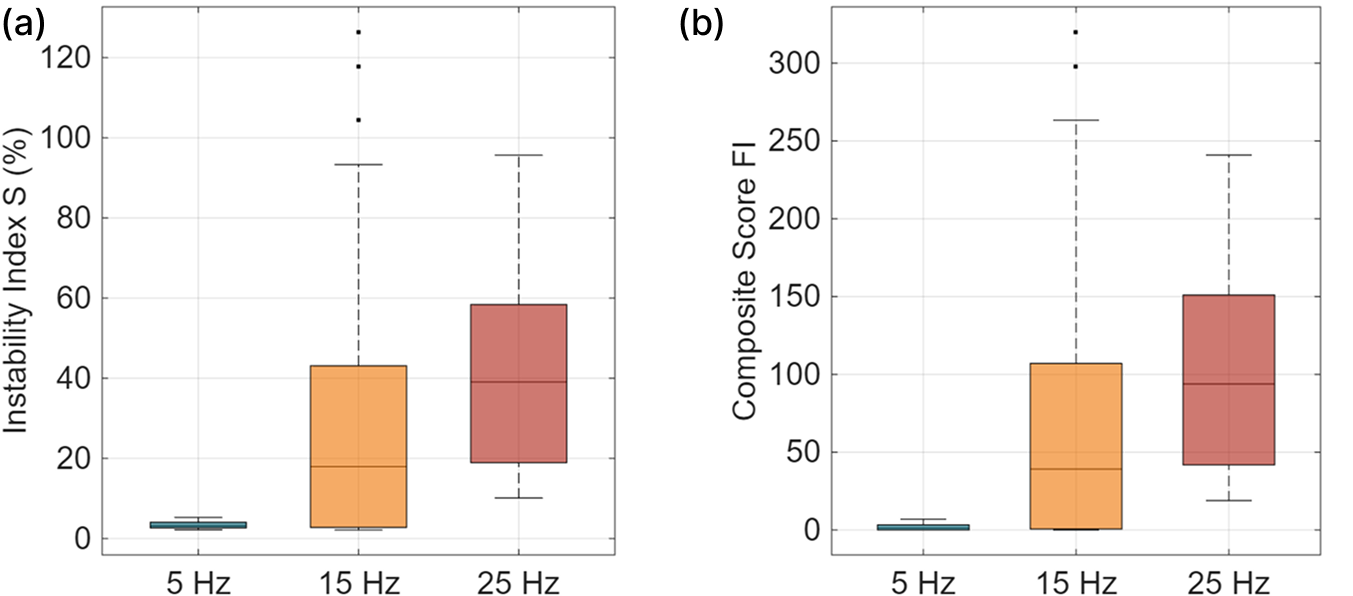}
\caption{
Window-wise distributions of (a) the instability index $S$ and (b) the baseline-referenced composite state index $FI$ during the sequential 5-, 15-, and 25-Hz stimulation stages.
}
\label{fig:ts}
\end{figure}

As shown in Fig.~\ref{fig:ts}, mechanical variability and baseline-referenced state deviation increased markedly during the later stimulation stages. The median $S$ increased from 3.16\% at 5~Hz to 17.95\% at 15~Hz and 39.07\% at 25~Hz. Similarly, the median $FI$ increased from 1.26 to 39.17 and 93.86, respectively, while the upper-tail values also increased substantially. In contrast, the median trend index was non-monotonic, changing from 11.77~\%\,min$^{-1}$ at 5~Hz to $-3.85$~\%\,min$^{-1}$ at 15~Hz and 20.53~\%\,min$^{-1}$ at 25~Hz. This behavior demonstrates that directional evolution and mechanical instability contain complementary information and should not be assumed to increase simultaneously.

Detailed descriptive statistics are summarized in Table~\ref{tab:state_metrics}.

\begin{table*}[!t]
\centering
\caption{Dynamic MMG state metrics across the sequential stimulation stages using 5-s windows and a 1-s step.}
\label{tab:state_metrics}
\scriptsize
\setlength{\tabcolsep}{4.5pt}
\begin{tabular}{lccccccccc}
\hline
& \multicolumn{1}{c}{Trend}
& \multicolumn{4}{c}{Instability Index $S$ (\%)}
& \multicolumn{4}{c}{Composite State Index $FI$ (a.u.)} \\
\cline{2-2} \cline{3-6} \cline{7-10}
Stage
& Median $T$
& Mean
& Median
& IQR
& $P_{95}$
& Mean
& Median
& IQR
& $P_{95}$ \\
& (\%\,min$^{-1}$)
& & & & & & & & \\
\hline
5 Hz
& 11.77
& 3.38
& 3.16
& 1.42
& 4.73
& 1.84
& 1.26
& 3.31
& 5.39 \\

15 Hz
& $-3.85$
& 24.73
& 17.95
& 40.33
& 83.50
& 57.32
& 39.17
& 106.41
& 208.93 \\

25 Hz
& 20.53
& 42.71
& 39.07
& 39.46
& 90.01
& 105.39
& 93.86
& 109.18
& 226.12 \\
\hline
\multicolumn{10}{p{0.97\textwidth}}{\scriptsize
$T$ represents the directional evolution of the MMG feature trajectory.
$S$ represents weighted relative mechanical variability.
$FI$ is a dimensionless composite deviation from the initial 5-Hz baseline period and should not be interpreted as a physiological fatigue percentage.} \\
\end{tabular}
\end{table*}

No window-level inferential test was applied because consecutive analysis windows overlapped substantially and were therefore strongly autocorrelated. In addition, stimulation was delivered sequentially in the fixed order of 5, 15, and 25~Hz, meaning that stimulation condition, elapsed time, and accumulated fatigue were not independently controlled. The results are therefore interpreted as descriptive evidence of evolving muscle mechanical state across the sequential stimulation protocol rather than as an isolated causal effect of stimulation frequency.

Together, $T$, $S$, and $FI$ provide a compact dynamic representation of the stimulation-evoked mechanical response. In particular, $T$ captures directional evolution, $S$ captures local instability, and $FI$ summarizes the overall departure from the initial mechanical state. These complementary quantities provide an interpretable state layer for subsequent mapping of the MMG response to stimulation-control decisions.

\subsection{Control-State Interpretation}

\begin{figure}
\centering
\includegraphics[width=0.6\linewidth]{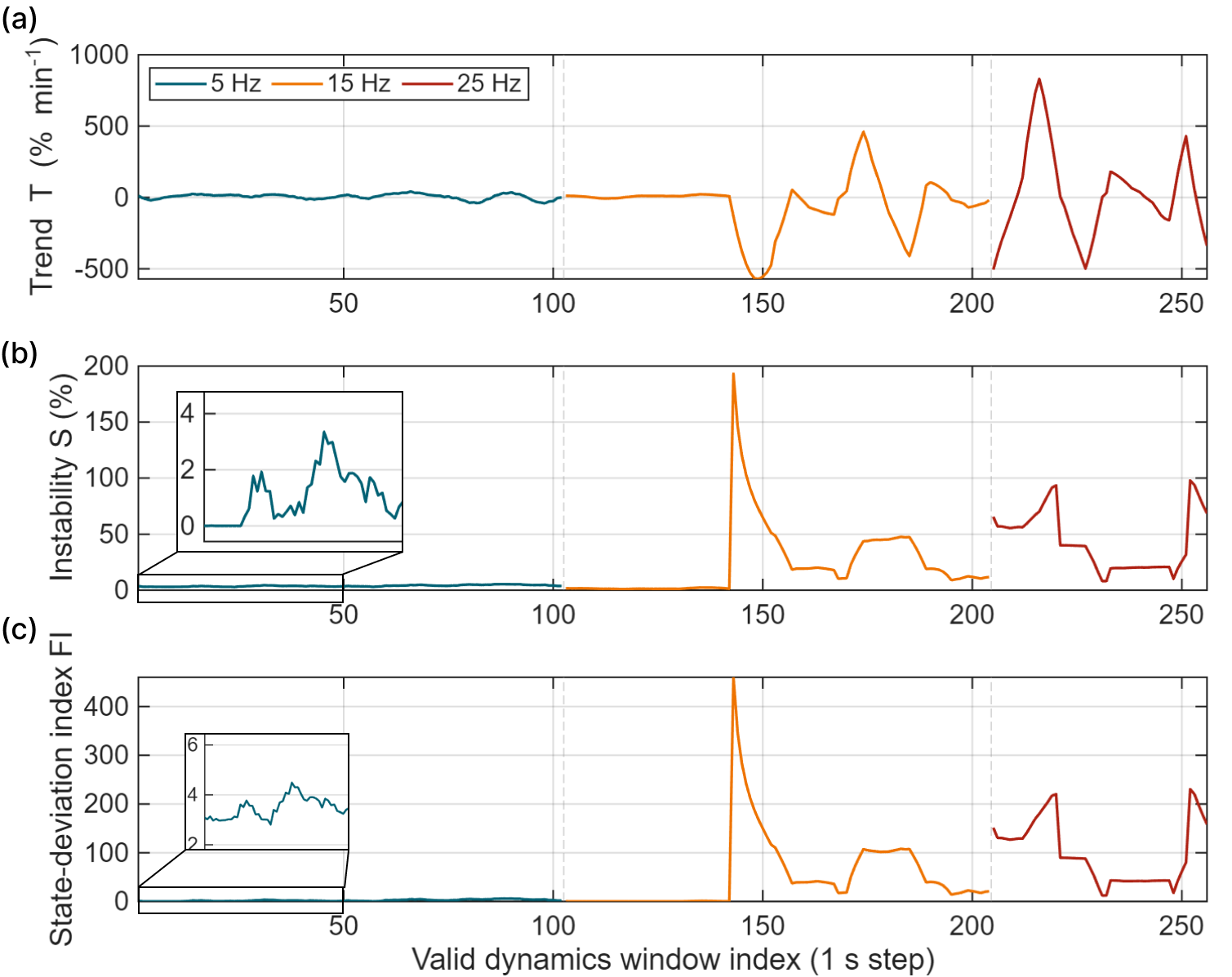}
\caption{
Block-wise temporal evolution of (a) the trend index $T$, (b) the instability index $S$, and (c) the baseline-referenced composite state index $FI$ across the sequential stimulation protocol.
}
\label{fig:trend}
\end{figure}

Figure~\ref{fig:trend} illustrates the evolution of the trend index $T$, instability index $S$, and baseline-referenced state-deviation index $FI$ across the selected stimulation segments. These indices provide complementary descriptions of the recorded mechanical response: $T$ describes the direction of coordinated feature evolution, $S$ quantifies relative local variability, and $FI$ summarizes positive departures from the initial reference state. The indices are interpreted as descriptors of stimulation-evoked mechanical behavior rather than direct measurements of physiological fatigue severity.

Three operational categories, \textit{Maintain}, \textit{Escalate}, and \textit{Stop}, were introduced to associate MMG-based response assessment with stimulation commands. Maintain denotes retention of the current stimulation setting, Escalate denotes progression to the next predefined stimulation level, and Stop denotes termination of stimulation. These names describe intended actions within the experimental protocol and do not establish a universal physiological relationship between muscle fatigue and stimulation progression. The retrospective classifier described in Section~4.4 used variability-derived labels, while the interpretation of its outputs within the stimulation workflow is described in Section~5.1.

\subsection{Temporal Control-State Classification}
\label{classification}
To evaluate whether MMG-derived operational categories could be recognized automatically, a sequence-based Long Short-Term Memory (LSTM) classifier was implemented. The classifier used temporal sequences of three dynamic descriptors calculated from RMS, MPF, and spectral entropy (SE). These classification descriptors are denoted by $T_{\mathrm{cls}}$, $S_{\mathrm{cls}}$, and $FI_{\mathrm{cls}}$ to distinguish the original classification formulation from the revised descriptive indices presented above.

Three representative muscle groups were included: quadriceps femoris (M1), biceps brachii (M5), and pectoralis major (M8). Three predefined analysis regions were selected from each muscle recording. Signals were segmented using a window length of 3000 samples and a step size of 1000 samples at a sampling frequency of 2150~Hz, corresponding to a window duration of 1.5~s and a step of 0.5~s. RMS was calculated within each window, while MPF and SE were obtained from the one-sided power spectral density estimated using Welch's method with a segment length of 1024 samples.

Local slopes and standard deviations of the three feature sequences were calculated over five consecutive feature estimates. Within each selected analysis region, the slope sequences were standardized using z-score normalization. PCA was applied to the directed slope matrix containing negative RMS slopes, positive MPF slopes, and positive SE slopes, and the normalized absolute loadings of the first principal component were used to construct $T_{\mathrm{cls}}$. The descriptor $S_{\mathrm{cls}}$ was calculated as the sum of the separately standardized local standard-deviation sequences of RMS, MPF, and SE, and $FI_{\mathrm{cls}}$ was defined as $T_{\mathrm{cls}}S_{\mathrm{cls}}$. Accordingly, the input vector at each dynamic feature point was
\begin{equation}
\mathbf{x}_t=\begin{bmatrix}T_{\mathrm{cls}}(t)&S_{\mathrm{cls}}(t)&FI_{\mathrm{cls}}(t)\end{bmatrix}^{\top}.
\end{equation}

Three operational labels were generated using the pooled distribution of $S_{\mathrm{cls}}$ across the selected regions and muscle recordings. The lower and upper thresholds were defined as $\theta_{\mathrm{low}}=P_{50}(S_{\mathrm{cls}})$ and $\theta_{\mathrm{high}}=P_{80}(S_{\mathrm{cls}})$, respectively. Each dynamic feature point was labeled according to
\begin{equation}
y_t=\begin{cases}0\;(\mathrm{Maintain}),&S_{\mathrm{cls}}(t)<\theta_{\mathrm{low}},\\1\;(\mathrm{Escalate}),&\theta_{\mathrm{low}}\leq S_{\mathrm{cls}}(t)<\theta_{\mathrm{high}},\\2\;(\mathrm{Stop}),&S_{\mathrm{cls}}(t)\geq\theta_{\mathrm{high}}.\end{cases}
\end{equation}
These labels represent relative variability categories assigned operational names within the experimental framework. They were not established using independent measurements of physiological fatigue or force-generating capacity, and the names alone do not validate the appropriateness of the corresponding stimulation actions.

Consecutive dynamic feature vectors were grouped into sequences of $L=20$ points, with each sequence assigned the label of its final point. For the nine specified 100000-sample regions, the implemented extraction procedure produces 828 dynamic feature points and 808 sequences. Sequences were constructed after concatenating the region-wise feature arrays. The resulting dataset was randomly divided into 70\% training and 30\% testing subsets, stratified by the three operational labels, using a random seed of 42. This procedure constituted a sequence-level random split rather than leave-one-subject-out validation.

The LSTM consisted of one recurrent layer with 32 hidden units followed by a fully connected three-class output layer. The final recurrent output was used for classification. Cross-entropy loss was optimized using Adam with a learning rate of $10^{-3}$, a batch size of 32, and 30 training epochs. Performance was summarized using class-wise precision, recall, F1-score, and confusion matrices.

\begin{figure}
\centering
\includegraphics[width=0.6\linewidth]{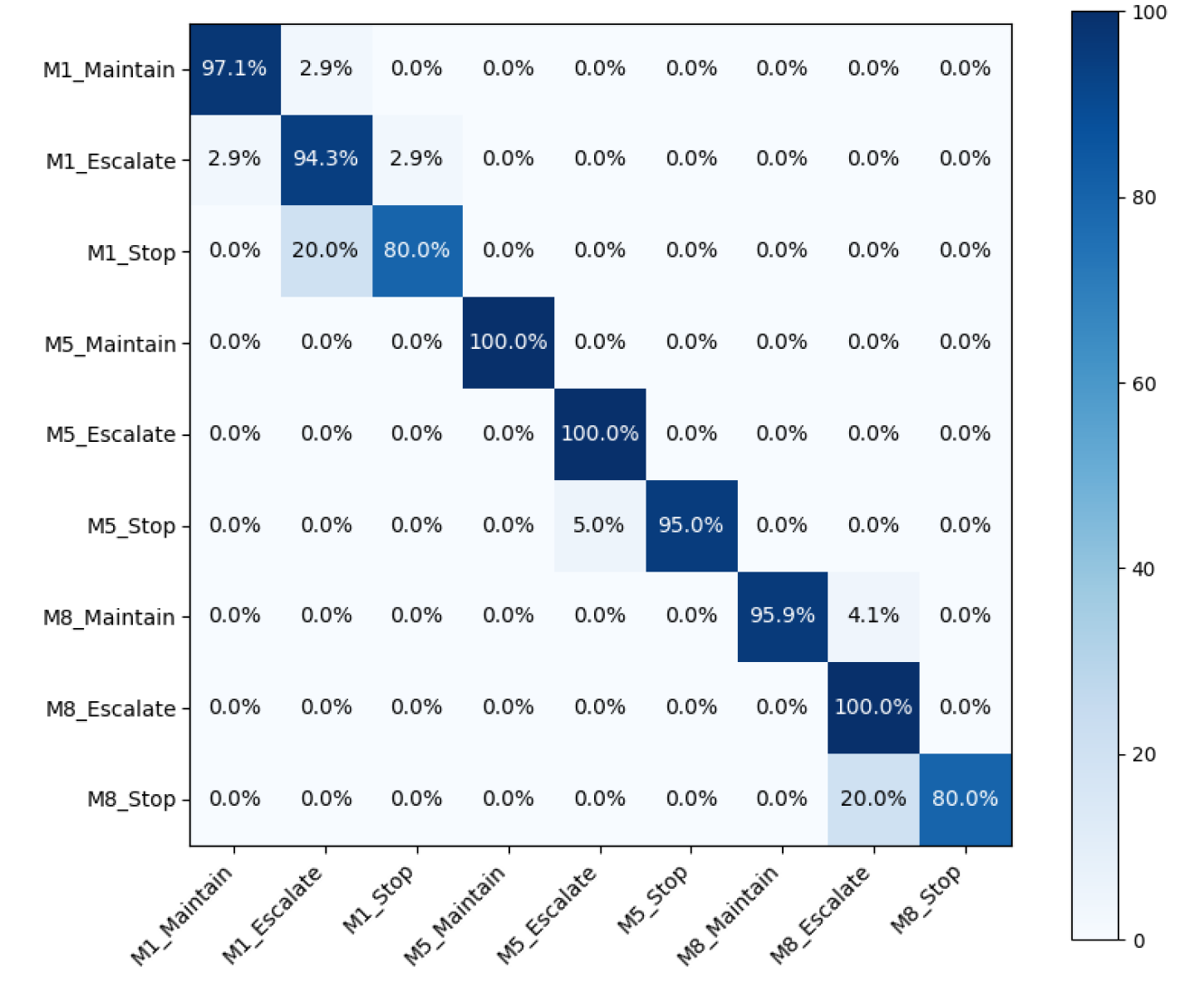}
\caption{Muscle-stratified $9\times9$ representation of the three-class LSTM confusion matrix (\%) under a random 70:30 sequence-level training--testing split. Each diagonal block displays control-class predictions for one known muscle recording (M1, M5, or M8), with rows normalized to percentages. Muscle identity was supplied from recording metadata rather than predicted by the network; off-diagonal muscle blocks are therefore zero by construction.}
\label{LR}
\end{figure}

Figure~\ref{LR} presents the three-class predictions separately for the three muscle groups. The diagonal entries indicate class-wise recall: for M1, the displayed values were 97.1\% for \textit{Maintain}, 94.3\% for \textit{Escalate}, and 80.0\% for \textit{Stop}; for M5, the corresponding values were 100\%, 100\%, and 95.0\%; and for M8, they were 95.9\%, 100\%, and 80.0\%, respectively. The $9\times9$ arrangement was obtained by combining the known muscle identity with the true or predicted control label. Consequently, it does not constitute joint nine-class recognition of muscle identity and control state.

Errors were concentrated in the \textit{Stop} category. For M1 and M8, 20.0\% of Stop samples were predicted as Escalate, compared with 5.0\% for M5. This error direction is relevant to stimulation control because a category associated with termination could be interpreted as a request for progression. The matrix therefore characterizes agreement with the operational labeling rule, while the reliability of stimulation termination requires separate evaluation.

Interpretation of these results is limited by the construction of the labels and evaluation dataset. The target category was determined directly from the final $S_{\mathrm{cls}}$ value, which was also included in the network input; thus, classification performance primarily measures reproduction of the threshold-based labeling rule rather than independent fatigue recognition. Furthermore, overlapping sequences were randomly partitioned, allowing strongly related samples to occur in both training and testing subsets. Region-wise transformations and global labeling thresholds were estimated before partitioning, and sequence construction after concatenation could include boundaries between analysis regions or muscle recordings. The present results should therefore be regarded as an exploratory retrospective classification analysis and do not establish subject-independent generalization or online closed-loop control performance.

\section{System-Level Experimental Validation}
\label{Data}

\subsection{Human-in-the-Loop Closed-Loop Operation}

\begin{figure}
\centering
\includegraphics[width=0.6\linewidth]{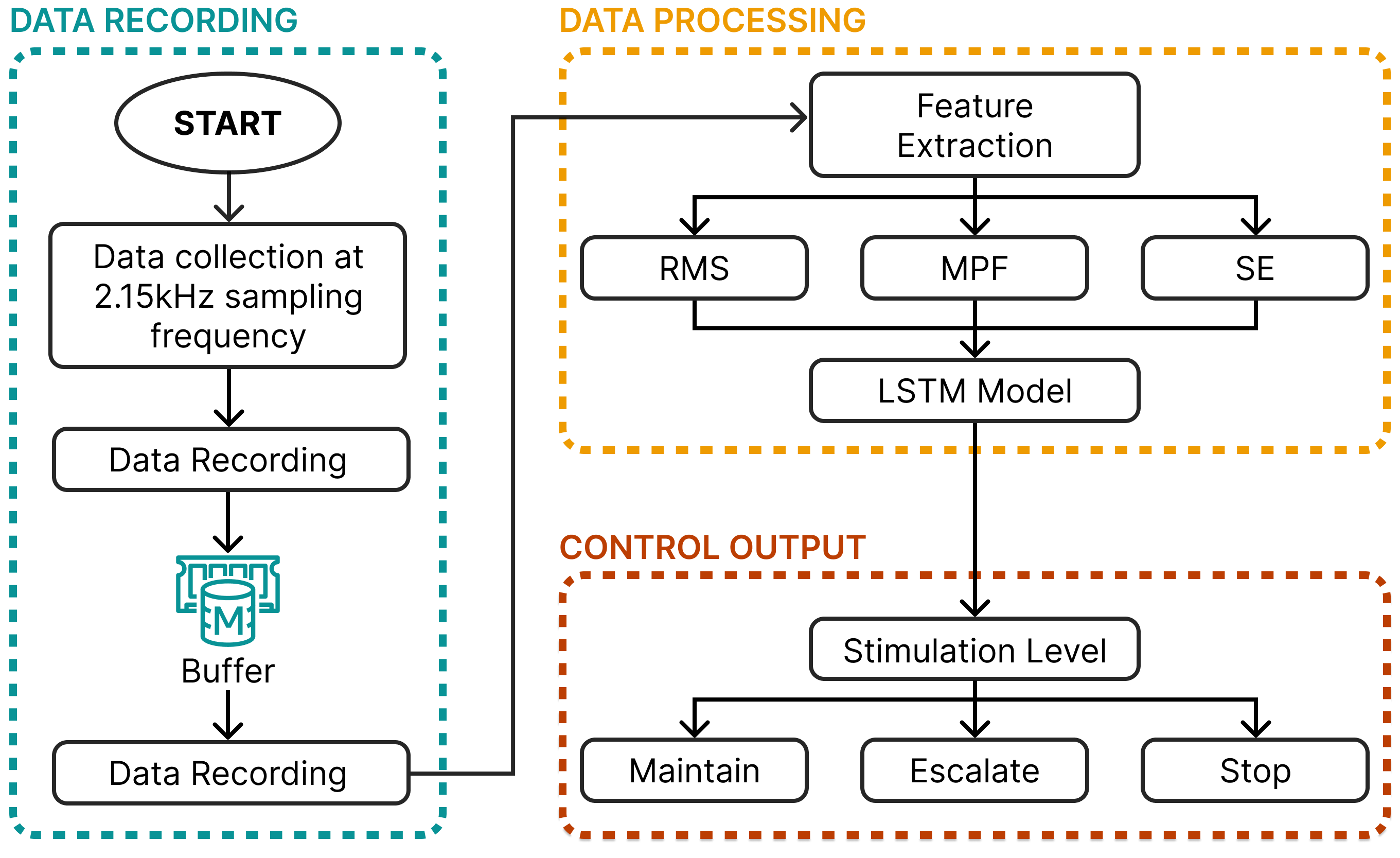}
\caption{MMG-guided stimulation workflow. MMG acquired during active FES is processed to obtain dynamic feature sequences for LSTM-based control-state prediction. The predicted state determines whether stimulation is maintained, advanced to the next predefined level, or terminated.}
\label{sys}
\end{figure}

The MMG--FES workflow links mechanical-response acquisition, LSTM-based state prediction, and stimulation adjustment, as illustrated in Fig.~\ref{sys}. During active stimulation, MMG was continuously acquired and processed to extract RMS, MPF, and spectral entropy. These features were used to calculate the dynamic descriptors $T_{\mathrm{cls}}$, $S_{\mathrm{cls}}$, and $FI_{\mathrm{cls}}$, following the classification procedure described in Section~\ref{classification}. Consecutive descriptor vectors were grouped into sequences of $L=20$ points and supplied to the trained LSTM to determine the operational control state.

The predicted class was selected from the largest LSTM output score and mapped to one of three stimulation actions. \textit{Maintain} retained the current stimulation setting, \textit{Escalate} requested progression to the next predefined stimulation level, and \textit{Stop} terminated stimulation. These actions represented decisions within the experimental stimulation protocol. The percentile thresholds described in Section~\ref{classification} were used to generate the reference labels during classifier development, whereas stimulation decisions were based on the resulting LSTM predictions. Participants' subjective reports were collected after the sessions and were not used to determine stimulation progression or termination.

The feedback pathway can therefore be summarized as
\begin{equation}
\mathrm{FES}
\rightarrow
\mathrm{MMG}
\rightarrow
\mathbf{x}_{t-L+1:t}
\rightarrow
\mathrm{LSTM}
\rightarrow
\hat{y}_t
\rightarrow
\mathrm{FES},
\end{equation}
where $\mathbf{x}_{t-L+1:t}$ denotes the sequence of dynamic descriptor vectors and $\hat{y}_t$ denotes the predicted operational class. This pathway allows the stimulation command to be informed by the mechanical response recorded during active stimulation.

The five-round experiment evaluated this workflow through repeated stimulation, recovery, and loaded elbow-flexion assessment. The feedback group received stimulation adjustments according to the LSTM-based decisions, while the comparison group followed a fixed-duration protocol. Cumulative active stimulation time characterized stimulation delivery, and post-recovery MMG and IMU descriptors characterized subsequent task responses. The retrospective classification analysis assessed agreement with MMG-derived operational labels, while the five-round experiment examined feedback-guided operation and repeated functional assessment. These complementary evaluations provide preliminary system-level evidence without establishing independent physiological fatigue recognition or comparative training efficacy.

\begin{equation}
\mathrm{FES}
\rightarrow
\mathrm{MMG}
\rightarrow
\mathrm{Muscle\ State\ Estimation}
\rightarrow
\mathrm{Control\ State}
\rightarrow
\mathrm{FES}.
\end{equation}

In contrast to a purely parameter-driven stimulation protocol, the subsequent stimulation command is therefore informed by the mechanical response measured from the muscle. MMG consequently functions as an active feedback signal rather than solely as an offline assessment modality, enabling stimulation and muscle-response monitoring to operate concurrently within the same framework.

This implementation establishes the operational link between stimulation-compatible MMG acquisition, temporal state estimation, and stimulation updating. The following experiment evaluates its use over repeated stimulation and recovery rounds by comparing cumulative stimulation time between MMG-guided and fixed-duration protocols and tracking MMG and movement descriptors during subsequent loaded elbow-flexion assessments. These measurements characterize how the feedback workflow operates in practice and how task-related responses evolve across rounds, providing a basis for subsequent controlled evaluation of training efficacy.

\subsection{Experimental Validation of MMG-Guided Muscle Training}

\begin{figure}
\centering
\includegraphics[width=0.8\linewidth]{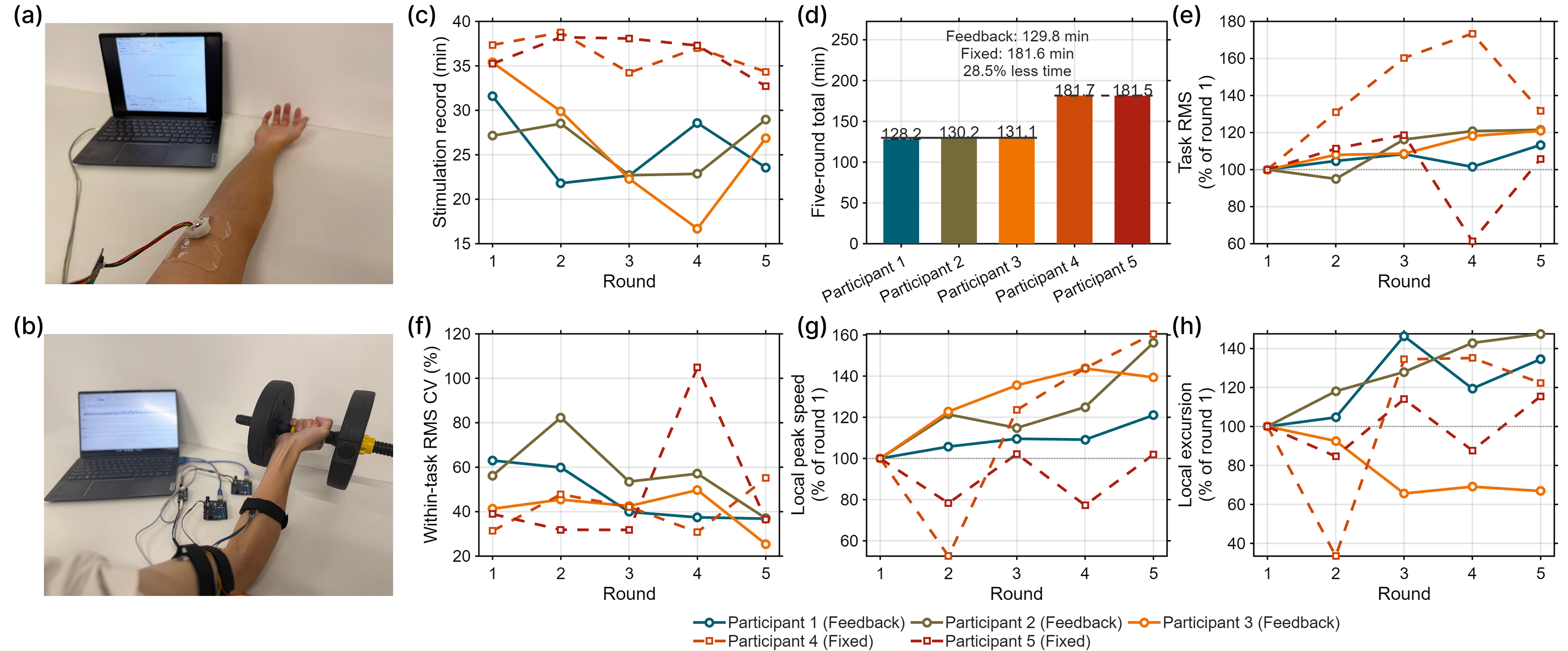}
\caption{Five-round experimental validation of the MMG--FES system. (a) Experimental setup and stimulation-site placement. (b) Loaded elbow-flexion assessment using a 2~kg dumbbell. (c) Stimulation duration per round, excluding rest. (d) Cumulative stimulation duration over five rounds. (e) Task MMG RMS. (f) Within-task sliding-window RMS CV. (g) IMU-derived local peak angular velocity. (h) IMU-derived local angular-excursion proxy. Values in (e), (g), and (h) are normalized to each participant's first round. Solid lines with circles indicate feedback participants (P1--P3); dashed lines with squares indicate fixed-duration participants (P4--P5).
}
\label{fig:training_validation}
\end{figure}

Five male participants with a mean age of approximately 23 years participated in the experiment. Their characteristics are summarized in Table~\ref{tab:training_participants}. Participants~1--3 underwent MMG-guided feedback stimulation, whereas Participants~4 and~5 followed a fixed-duration stimulation protocol. Each participant completed five rounds, comprising electrical stimulation, recovery, and a subsequent loaded elbow-flexion assessment. The experimental setup and stimulation-site placement are shown in Fig.~\ref{fig:training_validation}(a), and the assessment movement is illustrated in Fig.~\ref{fig:training_validation}(b).

\begin{table}[htbp]
\centering
\label{tab:training_participants}
\small
\begin{tabular}{lcccccc}
\hline
Participant & Sex & Age & Mass & Height & BMI & Training \\
            &     & (years) & (kg) & (cm) & (kg/m$^2$) & (years) \\
\hline
P1 & Male & 19 & 65 & 176 & 21.0 & 0 \\
P2 & Male & 21 & 52 & 175 & 18.0 & 0 \\
P3 & Male & 19 & 74 & 183 & 22.1 & 1 \\
P4 & Male & 20 & 63 & 171 & 20.8 & 1 \\
P5 & Male & 19 & 53 & 174 & 18.0 & 0 \\
\hline
\end{tabular}

\smallskip
\parbox{0.95\linewidth}{\footnotesize
BMI: body mass index. Training denotes previous resistance-training experience. P1--P3: feedback stimulation; P4--P5: fixed-duration stimulation.
}
\end{table}

During stimulation, MMG signals were continuously acquired and processed to determine the control state. In the feedback group, stimulation was maintained, advanced to the next predefined level, or stopped according to the MMG-based algorithm described in Section~5.1. The fixed group received stimulation for predefined durations without MMG-based adjustment. Approximately 48~h after each stimulation session, once participants reported subjective recovery, they performed eight elbow-flexion repetitions using a 2~kg dumbbell. The upper arm was held stationary while the forearm was raised from an approximately horizontal starting position. MMG and IMU signals were recorded during the task. Participants then rested for several hours before starting the next round. Reported stimulation durations excluded rest periods.

Task-related MMG was characterized using RMS and the coefficient of variation (CV) of sliding-window RMS within each task. IMU-derived descriptors comprised the median local peak angular velocity and a local angular-excursion proxy obtained from the selected movement segments. These descriptors represented motion at the sensor location rather than direct elbow-joint kinematics. Task RMS and both IMU descriptors were normalized to each participant's first-round values, which served as a post-stimulation reference rather than a pre-intervention baseline. Repeated measurements were summarized within participants.

As shown in Fig.~\ref{fig:training_validation}(c,d), cumulative stimulation durations over five rounds were 128.2, 130.2, and 131.1~min for the feedback participants, compared with 181.7 and 181.5~min for the fixed-duration participants. The corresponding group means were 129.8 and 181.6~min, representing 28.5\% less stimulation time in the feedback group. During the subsequent lifting assessments, all three feedback participants exhibited higher task RMS and lower within-task RMS variability in the final round than in the first round (Fig.~\ref{fig:training_validation}(e,f)). Local peak angular velocity also increased between the first and final rounds, although changes in local angular excursion differed across participants (Fig.~\ref{fig:training_validation}(g,h)). The velocity changes were therefore interpreted alongside excursion rather than as evidence of faster movement through an identical range.

In interviews conducted after stimulation or training, all five participants reported muscle fatigue and soreness resembling the sensations experienced after strenuous exercise. These reports described the perceived response to the sessions and were not used to determine stimulation progression or termination. Across five rounds, the feedback group received 28.5\% less cumulative stimulation time than the fixed-duration group. All three feedback participants also showed higher task RMS and lower within-task RMS variability in the final assessment than in the first, indicating changes in the magnitude and consistency of the recorded mechanical response. Local peak angular velocity increased, although accompanying changes in angular excursion varied between participants. These observations support the feasibility of linking MMG-guided stimulation with repeated post-recovery functional assessment. The small, unequal groups, the use of a first-round post-stimulation reference, and the absence of direct force measurements limit conclusions about strength gains or comparative training efficacy.

\subsection{Wearability and Signal Robustness}
To evaluate the practical stability of the CMS-based MMG sensing pathway during active electrical stimulation, additional experiments were performed under prolonged wear and representative interface and environmental perturbations. Five participants wore the sensor for 1.5~h, with assessments conducted at baseline and after 0.5, 1, and 1.5~h of wear. At each assessment, MMG signals were acquired and processed while FES remained active, allowing the mechanical response to be evaluated during concurrent sensing and stimulation.

Measurements were performed with participants seated to limit unrelated body motion. The assessment movements were performed during electrical stimulation, and RMS was calculated from the corresponding movement segments to characterize the magnitude of the recorded mechanical response. The reported RMS values therefore represent task-related MMG responses acquired during active FES. The same RMS calculation procedure was applied across assessment times and perturbation conditions.

Additional tests were conducted under simulated perspiration, loose attachment, and ambient acoustic noise, with electrical stimulation and MMG acquisition and analysis operating concurrently. Simulated perspiration was used to examine the influence of a moist skin--sensor interface, while loose attachment was introduced using hydrogel with reduced adhesion to reproduce deterioration of mechanical coupling during repeated use. Ambient acoustic noise was applied to assess the susceptibility of the capacitive microphone-based sensing pathway to environmental sound. RMS values obtained from the movement segments under each perturbation condition were compared with those obtained under nominal attachment.

\begin{table}
\centering
\caption{RMS values under prolonged wear and representative perturbation conditions.}
\label{tab:rms}
\begin{tabular}{lc}
\hline
\textbf{Condition} & \textbf{RMS (mV)} \\
\hline
Baseline (Nominal) & 51.09 \\
0.5 h Wear & 52.13 \\
1 h Wear & 55.46 \\
1.5 h Wear & 50.73 \\
Perspiration & 54.76 \\
Loose Attachment & 25.64 \\
Ambient Noise & 49.21 \\
\hline
\end{tabular}
\end{table}

As summarized in Table~\ref{tab:rms}, RMS remained comparable to the nominal value during prolonged wear, ranging from 50.73 to 55.46~mV across the 1.5-h observation period. Under simulated perspiration, the RMS value was 54.76~mV, while ambient noise produced an RMS of 49.21~mV, both remaining close to the nominal baseline of 51.09~mV.

In contrast, loose attachment reduced the RMS amplitude to 25.64~mV, corresponding to an approximately 50\% reduction relative to the nominal condition. This marked decrease indicates that degradation of sensor--skin mechanical coupling is the dominant failure mode among the tested perturbations. Because MMG measurement depends directly on transmission of muscle-generated vibration through the skin--sensor interface, insufficient attachment substantially attenuates the measured response.

Overall, the CMS-based MMG sensing pathway maintained comparable signal amplitude during prolonged wear, simulated perspiration, and ambient acoustic interference, whereas loose attachment produced substantial signal degradation. These results indicate that stable mechanical coupling at the skin--sensor interface is a critical requirement for continuous MMG-based feedback in wearable FES applications.

\section{Conclusions}

This study developed and experimentally evaluated an integrated MMG--FES framework that uses stimulation-evoked muscle mechanics to guide electrical stimulation. The capacitive MEMS microphone-based module continuously recorded mechanical responses during active FES across nine representative muscle groups. Complementary amplitude, spectral, and dynamic descriptors characterized the evolving mechanical response, while an exploratory three-class LSTM analysis evaluated agreement with MMG-derived operational labels using a random 70:30 sequence-level training--testing split. In the five-round system-level experiment, mean cumulative stimulation time was 129.8~min for the three feedback participants and 181.6~min for the two fixed-duration participants, corresponding to 28.5\% less stimulation time in the feedback group. All feedback participants exhibited higher task MMG RMS and lower within-task RMS variability in the final post-recovery elbow-flexion assessment than in the first. These results support the practical integration of continuous mechanical sensing, stimulation adjustment, and repeated functional assessment.

The findings provide preliminary system-level evidence, with interpretation limited by protocol-defined control labels, sequential stimulation conditions, and the small training cohort. The first-round post-stimulation reference and absence of direct force measurements also prevent firm conclusions about muscle-strength gains or comparative training efficacy. Although signal amplitudes remained comparable during prolonged wear, simulated perspiration, and ambient noise, loose attachment substantially attenuated the response, highlighting the importance of reliable skin--sensor coupling. Future studies should incorporate larger controlled cohorts, pre-intervention baselines, direct force or torque measurements, and standardized movement assessments to evaluate training outcomes and longer-term use. The proposed framework provides a basis for MMG-informed stimulation that responds to the measured mechanical state of the muscle.

\printcredits

\bibliographystyle{cas-model2-names}

\bibliography{cas-refs}


\end{document}